\documentclass[aps,prb,superscriptaddress,amsfonts,amsmath,amssymb,floatfix,reprint,longbibliography,nofootinbib]{revtex4-2}

\usepackage{booktabs}
\usepackage[dvipsnames]{xcolor}
\usepackage{multirow}
\usepackage{natbib}
\usepackage{siunitx}
\usepackage{times}
\usepackage{tikz}
\usepackage[version=4]{mhchem}

\usepackage{braket}

\usepackage{pgfplots}
\usepackage{pgfplotstable}
\pgfplotsset{width=\columnwidth,compat=1.9}
\usepackage[colorlinks=true, urlcolor=teal, linkcolor=teal, citecolor=teal]{hyperref}

\definecolor{googleB}{HTML}{4285F4}
\definecolor{googleG}{HTML}{34A853}
\definecolor{googleY}{HTML}{FBBC05}
\definecolor{googleR}{HTML}{EA4335}

\definecolor{mathmColor1}{rgb}{0.368417, 0.506779, 0.709798}
\definecolor{mathmColor2}{rgb}{0.880722, 0.611041, 0.142051}
\definecolor{mathmColor3}{rgb}{0.560181, 0.691569, 0.194885}
\definecolor{mathmColor4}{rgb}{0.922526, 0.385626, 0.209179}
\definecolor{mathmColor5}{rgb}{0.528488, 0.470624, 0.701351}
\definecolor{mathmColor6}{rgb}{0.772079, 0.431554, 0.102387}
\definecolor{mathmColor7}{rgb}{0.363898, 0.618501, 0.782349}
\definecolor{mathmColor8}{rgb}{1, 0.75, 0}
\definecolor{mathmColor9}{rgb}{0.647624, 0.37816, 0.614037}
\definecolor{mathmColor10}{rgb}{0.571589, 0.586483, 0.}
\definecolor{mathmColor11}{rgb}{0.915, 0.3325, 0.2125}
\definecolor{mathmColor12}{rgb}{0.400822, 0.522007, 0.85}
\definecolor{mathmColor13}{rgb}{0.972829, 0.621644, 0.073362}
\definecolor{mathmColor14}{rgb}{0.736783, 0.358, 0.503027}
\definecolor{mathmColor15}{rgb}{0.280264, 0.715, 0.429209}

\begin{document}

\title{Search for a gapped \texorpdfstring{$\mathbb{Z}_2$}{Z2} spin liquid at the stripe-to-spiral transition of the\\ triangular-lattice \texorpdfstring{$J_1$-$J_2$}{J1-J2} Heisenberg antiferromagnet}

\newcommand{\FUB}{Dahlem Center for Complex Quantum Systems and Institut f\"{u}r Theoretische Physik, Freie Universit\"{a}t Berlin, Arnimallee 14, 14195 Berlin, Germany}

\newcommand{\HZB}{Helmholtz-Zentrum Berlin f\"{u}r Materialien und Energie, Hahn-Meitner-Platz 1, 14109 Berlin, Germany}

\newcommand{\IIT}{Indian Institute of Technology Madras, Department of Physics and Quantum Centre of Excellence for Diamond and Emergent Materials (QuCenDiEM), Chennai 600036, India}

\author{Philipp Schmoll}
\affiliation{\FUB}

\author{Jan Naumann}
\affiliation{\FUB}

\author{Roberto Losada}
\affiliation{\FUB}
\affiliation{\HZB}

\author{Jens Eisert}
\affiliation{\FUB}
\affiliation{\HZB}

\author{Yasir Iqbal}
\affiliation{\IIT}


\begin{abstract}

  Large-$N$ theory predicts that a noncollinear magnet disordered by quantum fluctuations can become a gapped $\mathbb{Z}_2$ spin liquid. Field-theoretical arguments place this state next to incommensurate spiral order, near the boundary with a collinear phase. Establishing such a ground state in a simple spin-rotation-invariant Heisenberg model remains an open problem. We examine one such candidate, the spin-$1/2$ $J_1$-$J_2$ Heisenberg antiferromagnet on the triangular lattice for $J_2/J_1\geq1$, where collinear stripe order gives way continuously to an incommensurate spiral in the classical limit. Early spin-wave studies disagreed on whether magnetic order survives at this transition, and the incommensurate pitch is difficult to resolve on finite clusters or with fixed unit cells. Using a three-site coarse-grained spiral projected entangled-pair state ansatz, we determine the ordering wave vector $\mathbf{k}=(0,k)$ variationally by minimizing the energy directly in the thermodynamic limit. Stripe order with $\mathbf{k}=(0,\pi)$ persists up to $J_2/J_1\simeq1.45$, well beyond the classical boundary at $J_2/J_1=1$. The optimized wave vector then evolves smoothly towards $\mathbf{k}=(0,2\pi/3)$, which describes coplanar $120^\circ$ order on three decoupled triangular sublattices in the limit $J_2/J_1\rightarrow\infty$. Finite-bond-dimension extrapolations give an ordered moment of about $60\%$ of its classical value throughout $1\leq J_2/J_1\leq2$, with a shallow minimum near the stripe-to-spiral transition. We find no evidence for an intervening nonmagnetic phase. The persistence of magnetic order is consistent with the stripe state softening along only one lattice direction.

\end{abstract}

\maketitle

\section{Introduction}

Among the quantum spin liquids proposed for frustrated magnets~\mbox{\cite{Balents2010,Savary2017}}, the gapped $\mathbb{Z}_2$ spin liquid is the one with the most complete theoretical description.
It emerged from the large-$N$ theory of frustrated quantum antiferromagnets developed by Read and Sachdev~\cite{Read1991,Sachdev1991,Sachdev1992}, and from fermionic mean-field theory~\cite{Wen1991}.
In the Schwinger-boson formulation, the outcome of disordering a magnet by quantum fluctuations depends on the nature of its spin correlations.
If they are collinear, the spinons are confined and, for half-integer spin, the paramagnet develops valence-bond-solid order~\cite{Read1989,Read1990}.
If they are noncollinear, a charge-2 Higgs field remains condensed in the paramagnet and reduces the U(1) gauge symmetry to $\mathbb{Z}_2$.
The spinons are then deconfined, gapped, spin-$1/2$ bosons, and the ground state is topologically ordered~\cite{Read1991,Sachdev1991,Sachdev1992}.
The existence of such a phase is not in question, since it is realized in exactly solvable and other well-controlled models~\cite{Kitaev2003,Moessner2001,Balents2002}.
None of these, however, is a spin-rotation-invariant Hamiltonian with two-spin exchange.
For Heisenberg models, the situation is unsettled.
Proposals of a gapped $\mathbb{Z}_2$ liquid on the kagome lattice~\cite{Yan2011,Depenbrock2012,Mei2017} and in the triangular-lattice $J_1$-$J_2$ model near \mbox{$J_2/J_1\simeq1/8$}~\cite{Zhu2015,Hu2015,Jiang2023} are contested by evidence for gapless states in the same models~\cite{Iqbal2013,Liao2017,He2017,Kaneko2014,Bishop2015,Iqbal2016,Hu2019,Drescher2023,Wietek2024,Budaraju2025}.
A parent Hamiltonian in the practical sense, that is, a simple spin-rotation-invariant model for which variational calculations establish the gapped $\mathbb{Z}_2$ liquid as the ground state, has not been identified in the more than three decades since the state was proposed.

The theory also indicates where to look.
In the large-$N$ phase diagram of the square-lattice $J_1$-$J_2$-$J_3$ model, the phases with incommensurate spiral order have quantum-disordered counterparts with incommensurate short-range correlations and deconfined spinons.
These quantum-disordered phases retain the broken lattice rotation symmetry of the spiral~\cite{Read1991,Sachdev1991}.
Capriotti and Sachdev made this expectation specific for the $J_1$-$J_3$ model~\cite{Capriotti2004b}.
Classically, N\'eel order gives way to a spiral at the Lifshitz point $J_3=J_1/4$, where the spin stiffness vanishes and the spin-wave dispersion becomes quadratic.
The fluctuation corrections then diverge.
Within this theory, magnetic long-range order is lost in a finite window around the Lifshitz point for any finite spin $S$~\cite{Ioffe1988,Capriotti2004b}.
With Berry phases taken into account, the sequence of phases expected for half-integer $S$ is N\'eel order, a valence-bond solid, a $\mathbb{Z}_2$ spin liquid with Ising nematic order, and spiral order, unless a first-order transition preempts part of it~\cite{Capriotti2004b}.
The $\mathbb{Z}_2$ liquid thus appears when an incommensurate spiral is disordered on approaching its boundary with a collinear phase.
Early density-matrix renormalization group calculations for $S=1/2$ indeed suggested a gapped state without broken translation symmetry in the square-lattice $J_1$-$J_3$ model~\cite{Capriotti2004a}.
More recent numerical studies, however, find a valence-bond solid directly adjacent to the spiral phase~\cite{Wu2022J1J3,Liu2024J1J2J3}.
The theoretical scenario nevertheless suggests a search strategy: find Heisenberg models in which a collinear phase and an incommensurate spiral phase meet at a continuous classical transition, and determine what happens to the magnetic order near that transition for $S=1/2$.

The spin-$1/2$ $J_1$-$J_2$ Heisenberg antiferromagnet on the triangular lattice, the lattice for which the resonating-valence-bond state was originally proposed~\cite{Anderson1973}, is one of the simplest models of this kind.
Its classical phase diagram~\cite{Jolicoeur1990} contains the coplanar $120^\circ$ order of the nearest-neighbor model for $J_2/J_1<1/8$.
At $J_2=0$, this order is also established in the ground state of the spin-$1/2$ model~\cite{Bernu1994,Capriotti1999,White2007,Li2022,Naumann2026}.
For $1/8<J_2/J_1<1$ the classical ground states form a continuously degenerate four-sublattice manifold, from which quantum and thermal fluctuations select the three collinear stripe states~\cite{Jolicoeur1990,Chubukov1992,Korshunov1993,Lecheminant1995}.
At $J_2/J_1=1$ the stripe state becomes unstable, in a continuous transition, towards an incommensurate spiral.
The wave vector of the spiral moves away from the midpoint of the Brillouin-zone edge and reaches the value corresponding to $120^\circ$ order on three decoupled sublattices only for $J_2/J_1\rightarrow\infty$.
The classical state thus changes at two values of $J_2/J_1$, and already the first spin-wave study found the ordered moment of the spin-$1/2$ model to vanish in a narrow window around each of them, raising the possibility of nonclassical ground states in both~\cite{Jolicoeur1990}.

The two windows have had very different histories.
The one around $J_2/J_1\simeq1/8$ became one of the most intensively studied problems in frustrated magnetism.
A nonmagnetic regime between $120^\circ$ order and stripe order is found there by a variety of methods~\cite{Manuel1999,Kaneko2014,Li2015,Zhu2015,Hu2015,Iqbal2016,Saadatmand2017}, and whether it is the gapped $\mathbb{Z}_2$ liquid or a gapless state remains under debate~\cite{Zhu2015,Hu2015,Bishop2015,Iqbal2016,Hu2019,Jiang2023,Drescher2023,Wietek2024,Budaraju2025,Jiang2026,Kovalska2026,Ma2026}.
The window at the stripe-to-spiral transition, in contrast, has been left aside, although it is the one that matches the scenario described above: a continuous classical transition between a collinear state and an incommensurate spiral state.
The semiclassical analysis did not settle its fate.
In linear spin-wave theory, the critical spin value below which the ordered moment vanishes was found to diverge as $J_2/J_1 \to 1$~\cite{Jolicoeur1990}.
Chubukov and Jolicoeur have shown, however, that the stripe state softens along only one lattice direction, with a spin-wave dispersion of $\epsilon_{\mathbf{q}} \propto ( q_{\perp}^2 + q_{\parallel}^4)^{1/2}$ around the ordering wave vector, where $q_\parallel$ is the component of $\mathbf{q}$ along the direction in which the wave vector becomes incommensurate.
The infrared contribution to the ordered-moment correction is then finite, and the transition point shifts at order $1/S$~\cite{Chubukov1992}.
In this respect the transition differs from the Lifshitz point of the square-lattice model, and the survival of magnetic order for $S=1/2$ becomes a quantitative question that the $1/S$ expansion cannot answer.
Exact diagonalization is restricted to small periodic clusters, which do not accommodate an incommensurate wave vector~\cite{Jolicoeur1990,Deutscher1993,Lecheminant1995}, and the later spin-wave~\cite{Ivanov1993}, Schwinger-boson~\cite{Manuel1999}, coupled-cluster~\cite{Li2015,Bishop2015}, variational Monte Carlo~\cite{Kaneko2014,Iqbal2016}, and density-matrix renormalization group studies~\cite{Zhu2015,Hu2015,Saadatmand2017,Jiang2023} of the model were, to our knowledge, all confined to $J_2/J_1\leq1$.
Harmonic bond-operator theory places the stripe instability at $J_2/J_1=1$ but does not track the pitch in the spiral phase~\cite{Syromyatnikov2022}.
For $S=1/2$, however, it remains unclear where the stripe-to-spiral transition occurs, how the pitch evolves, and whether magnetic order survives across the transition.

Two features of the regime $J_2/J_1\geq1$ make it difficult to access.
To represent the incommensurate pattern of local moments directly in the thermodynamic limit, we need an ansatz that does not constrain the pitch to a commensurate unit cell.
In addition, the regime of dominant next-nearest-neighbor interactions poses a specific challenge for numerical methods and, in particular, for tensor networks.
As the three sublattices decouple, their individual geometric frustration remains, while the dominant correlations span larger distances in the original lattice.
\emph{Projected entangled-pair states} 
(PEPS) offer a natural framework for this~\cite{Verstraete2004,Jordan2008,Cirac2021}.
In particular, PEPS methods have proved successful in addressing 
long-standing questions in frustrated magnetism, including on more 
exotic lattices such as the kagome~\cite{Liao2017}, Shastry-Sutherland~\cite{Corboz2013,Corboz2026}, shuriken~\cite{Schmoll2023,Jahromi2026}, and maple-leaf lattices~\cite{Schmoll2026,Nyckees2025}.
In the present context, the most natural and faithful ansatz 
would be a PEPS defined directly on the triangular lattice, giving every lattice direction its own virtual bond~\cite{Naumann2026}.
The price, however, is a large contraction cost, as the local 
tensor carries six virtual indices, and the entanglement it 
accommodates already at moderate bond dimension requires correspondingly large environments in the \emph{corner transfer matrix renormalization group} (CTMRG) contraction~\cite{Nishino1996,Orus2009}.
A too small environment bond dimension distorts the variational landscape through truncation and can stall the optimization while the energy gradient is still appreciable.
This is especially relevant for triangular-lattice PEPS, where the largest computationally accessible environment dimension cannot always capture the entanglement supported by the ansatz.

In this work, we investigate whether magnetic order survives the stripe-to-spiral transition for $S=1/2$.
We take the complementary route and map a three-site coarse graining of the triangular lattice onto an effective square lattice~\cite{Chi2022,Ma2026}.
At fixed bond dimension the square-lattice PEPS network is the less expressive of the two, since several microscopic lattice links are mapped into the same virtual bond and one diagonal direction of the effective lattice has no virtual bond of its own.
In exchange, its rank-five tensors and the square-lattice CTMRG algorithms are considerably cheaper, in particular in combination with the recently introduced subspace-iteration CTMRG~\cite{Zhang2026f}, so that both the PEPS bond dimension $D$ and the environment dimension $\chi$ can be raised systematically.
Indeed, recent square-lattice infinite PEPS studies built on related embeddings reach bond and environment dimensions large enough for systematic finite-bond-dimension extrapolations~\cite{Ma2026}.

To study the model, we combine the coarse-grained square-lattice network with the spiral PEPS construction of Ref.~\cite{Hasik2024}.
The coarse graining keeps the dominant next-nearest-neighbor $J_2$ interactions local, while the spiral wave vector $\mathbf{k}=(0,k)$, defined on the original triangular lattice, is optimized alongside the tensor entries.
This allows us to capture incommensurate magnetic order directly in the thermodynamic limit while retaining the computational advantages of a single-tensor square-lattice PEPS.

We find that stripe order persists up to $J_2/J_1\simeq1.45$.
The shift of the transition has the sign expected from spin-wave theory~\cite{Chubukov1992}, but for $S=1/2$ it amounts to almost half of the classical value.
Beyond the transition, the optimized wave vector departs continuously from the stripe value, but stays closer to it than in the classical spiral, approaching the asymptotic commensurate $120^\circ$ order of the three decoupled triangular sublattices only slowly.
Finite-bond-dimension extrapolations give an ordered moment of about $60\%$ of its classical value for $1\leq J_2/J_1\leq2$, with a shallow minimum near the transition, and reveal no nonmagnetic window.
Additional results for $2\leq J_2/J_1\leq4$ support the continuation of spiral order beyond this interval and, together with the known ordered decoupled limit, suggest that magnetic order persists as $J_2/J_1\rightarrow\infty$.
We thus find no compelling evidence for a disordered spiral near the stripe-to-spiral transition in the $J_1$-$J_2$ model.
As we discuss in Sec.~\ref{sec:conclusion}, the persistence of magnetic order is consistent with the one-directional softening identified in Ref.~\cite{Chubukov1992}.

\section{Model and Methods}

\begin{figure}[ht]
  \centering
  \includegraphics[width=0.95\columnwidth]{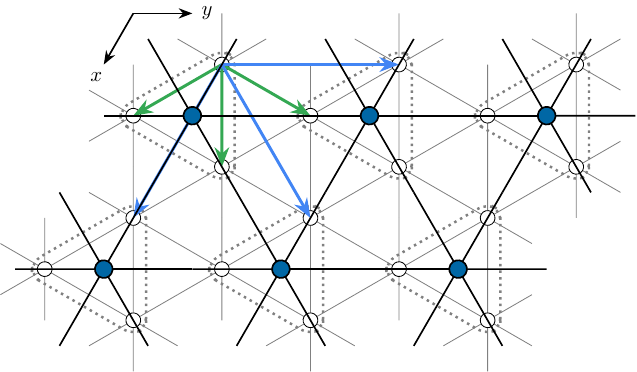}
  \caption{Visualization of the nearest-neighbor (green) and next-nearest-neighbor (blue) interactions and the coarse graining of the triangular lattice into effective three-site unit cells. The effective sites again form a triangular lattice, with each site carrying physical dimension $p^3$. We represent this geometry by a square-lattice PEPS ansatz with four virtual bonds, treating the third direction of the effective triangular lattice as diagonal next-nearest-neighbor interactions in the square-lattice embedding.}
  \label{fig:triangularLattice_2}
\end{figure}

We study the spin-$1/2$ Heisenberg model on the triangular lattice with nearest-neighbor and next-nearest-neighbor interactions,
\begin{align}
  \mathcal{H} = {\color{googleG} J_1} \sum_{\langle i,j \rangle} \boldsymbol{S}_i \cdot \boldsymbol{S}_j + {\color{googleB} J_2} \sum_{\langle\langle i,j \rangle\rangle} \boldsymbol{S}_i \cdot \boldsymbol{S}_j,
  \label{eq:HeisenbergHamiltonian}
\end{align}
where $\langle \cdot \rangle$ and $\langle\langle \cdot \rangle\rangle$ denote first- and second-neighbor bonds, respectively.
We take $J_1,J_2>0$ and denote their ratio by $\alpha={\color{googleB} J_2}/{\color{googleG} J_1}$.
As sketched in Fig.~\ref{fig:triangularLattice_2}, three spins of the original lattice are combined into a single coarse-grained physical site.
The resulting effective sites again form a triangular lattice and have local physical dimension $p^3=8$, where $p=2$ is the dimension of a single spin-$1/2$ Hilbert space.
We encode this geometry with a square-lattice PEPS by representing two lattice directions as nearest-neighbor bonds and the third as a diagonal next-nearest-neighbor interaction.
The corresponding rank-five tensor $A$ has four virtual indices of bond dimension $D$ and contains $p^3D^4$ real entries before symmetry reduction.
This mapping preserves the locality of the Hamiltonian, as all terms act either within one coarse-grained site or between nearest-neighbor or diagonally adjacent effective sites.
This construction involves two successive compromises in variational expressiveness.
First, the three-site coarse graining maps two microscopic nearest-neighbor bonds of the original lattice onto a single virtual index of the effective triangular lattice.
Second, representing this effective lattice by a square-lattice PEPS removes the direct virtual bond along the diagonal direction, so that correlations in this direction must be mediated through the remaining virtual bonds.
The resulting lower tensor rank, however, substantially reduces the contraction cost and permits larger PEPS and environment bond dimensions, enabling more stable optimizations and finite-bond-dimension extrapolations that are more demanding with either a native or a coarse-grained triangular-lattice PEPS ansatz.

To capture incommensurate magnetic order within this framework, we combine the coarse-grained square-lattice ansatz with the spiral PEPS construction of Ref.~\cite{Hasik2024}.
The many-body wave function is generated from a single rank-five PEPS tensor together with site-dependent rotations about the $y$ axis parametrized by $\mathbf{k}=(0,k)$.
Since these rotations are real in the $S^z$ basis, we can keep the PEPS tensor real, thereby confining the local magnetization to the $xz$ plane.
We specify $\mathbf k$ by its phase increments along the primitive translations $\mathbf a_1,\mathbf a_2$ of the original triangular lattice and restrict the variational search to $k_x=0$.
With this convention, the stripe pattern considered here corresponds to $\mathbf{k}=(0,\pi)$.
We use state-of-the-art variational PEPS energy minimization~\cite{Corboz2016,Vanderstraeten2016}, optimizing the tensor entries and the scalar wave-vector component $k$ simultaneously.
The gradient is obtained by automatic differentiation (AD)~\cite{Liao2019,Hasik2021,Naumann2024,Francuz2025}.
Commensurate states such as stripe order and incommensurate spiral phases are thereby treated on the same footing, without an explicitly enlarged unit cell.

To estimate the infinite-bond-dimension limit, we extrapolate the energy per microscopic spin $E_0(D)$ using a power law in $1/D$~\cite{Chi2022,Ma2026} and the squared ordered moment $m^2(D)$ using a linear fit in $1/D$~\cite{Ma2026}.
The two fits take the form
\begin{equation}
  \begin{aligned}
    E_0(D) &= E_\infty + aD^{-\beta},\\
    m^2(D) &= m_\infty^2 + bD^{-1}.
  \end{aligned}
  \label{eq:finiteDfits}
\end{equation}
The fit parameters are the limiting values $E_\infty$ and $m_\infty^2$, together with $a$, $b$, and $\beta$.
We define the squared magnetic order parameter as the mean of the squared local moments on the three microscopic spins in a coarse-grained site,
\begin{align}
  m^2 = \frac{1}{3}\sum_{\ell=1}^{3}
        \bigl|\langle\boldsymbol{S}_\ell \rangle\bigr|^2.
\end{align}
The fitted limits depend on the range of bond dimensions used. Appendix~\ref{app:stabilityOrderParameterExtrapolations} examines this dependence for $m_\infty^2$.
For the main analysis over \mbox{$1\leq J_2/J_1\leq2$}, we fit the energy $E_0(D)$ using \mbox{$D=3,\ldots,7$} and the squared magnetic order parameter $m^2(D)$ using \mbox{$D=4,\ldots,7$}.
Finite-correlation-length scaling provides a complementary extrapolation strategy for gapless PEPS, including magnetically ordered states with Goldstone modes~\cite{Corboz2018,Rader2018}.
For the bond dimensions accessible here, we found finite-correlation-length extrapolations to be less stable than the finite-$D$ fits and therefore use the latter throughout this work.

The small-$\alpha$ side of the phase diagram, with its $120^\circ$ coplanar order, an intermediate quantum-disordered phase and a stripe-ordered phase, has been mapped out in detail using different numerical techniques~\cite{Zhu2015,Hu2015,Iqbal2016,Saadatmand2017,Ma2026}.
In contrast, our interest lies at $\alpha \geq 1$.
At the classical transition $\alpha=1$, the stripe phase gives way to a spiral with a continuously varying wave vector $\mathbf{k}=(0,k)$~\cite{Chubukov1992}.
Conventional infinite PEPS calculations based on fixed unit cells are poorly suited to this regime, since an accurate representation of the incommensurate order would demand very large unit cells and a correspondingly rapid growth in the number of variational parameters.
Optimizing $k$ variationally overcomes this problem~\cite{Hasik2024}.

\begin{figure}[ht]
  \centering
  \includegraphics[width=0.75\columnwidth]{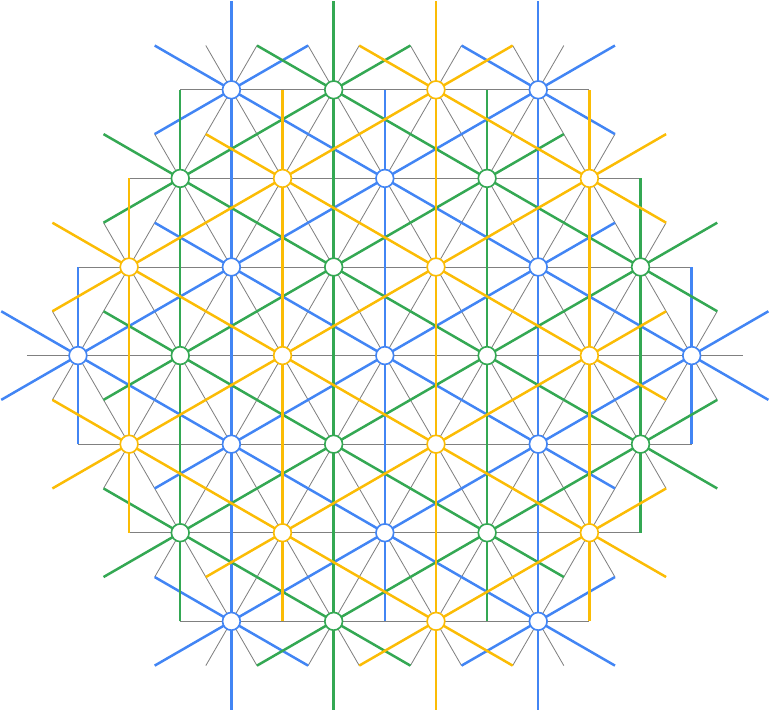}
  \caption{In the limit $J_2/J_1 \rightarrow \infty$, the $J_1$-$J_2$ Heisenberg model decomposes into three independent nearest-neighbor Heisenberg models on triangular sublattices.}
  \label{fig:triangularLattice_largeJ2_2}
\end{figure}

As $\alpha \rightarrow \infty$, the nearest-neighbor coupling becomes negligible and the model decomposes into three independent triangular-lattice Heisenberg models generated by the $J_2$ bonds (see Fig.~\ref{fig:triangularLattice_largeJ2_2}), each of which is expected to develop the familiar $120^\circ$ order of the nearest-neighbor triangular antiferromagnet~\cite{Capriotti1999,White2007}.
On the spiral branch considered here, $\mathbf{k}=(0,2\pi/3)$ realizes this order.
In the decoupled limit, the three sublattices can be rotated independently.
The optimization of $k$ therefore traces a single path from the stripe state at $\mathbf{k}=(0,\pi)$, through a possible incommensurate regime, towards $\mathbf{k}=(0,2\pi/3)$.

Along this path, we restrict the variational ansatz to states that preserve the reflection $\sigma_v$ generating the subgroup $C_s$.
For the coarse-grained triangular-lattice PEPS, the reflection axis lies along the diagonal virtual bond (the $x+y$ direction of the effective lattice).
We impose the reflection by simultaneously permuting the virtual indices and the three physical spins within the coarse-grained cell.
Our coarse-graining arrangement was chosen such that the same reflection has a compatible representation in the square-lattice embedding, and we impose the corresponding constraint on the rank-five tensor as well.
This constraint reduces the number of independent variational parameters and stabilizes the optimization, as discussed in App.~\ref{app:symmetricPEPS}.

\section{Results}
\label{sec:results}

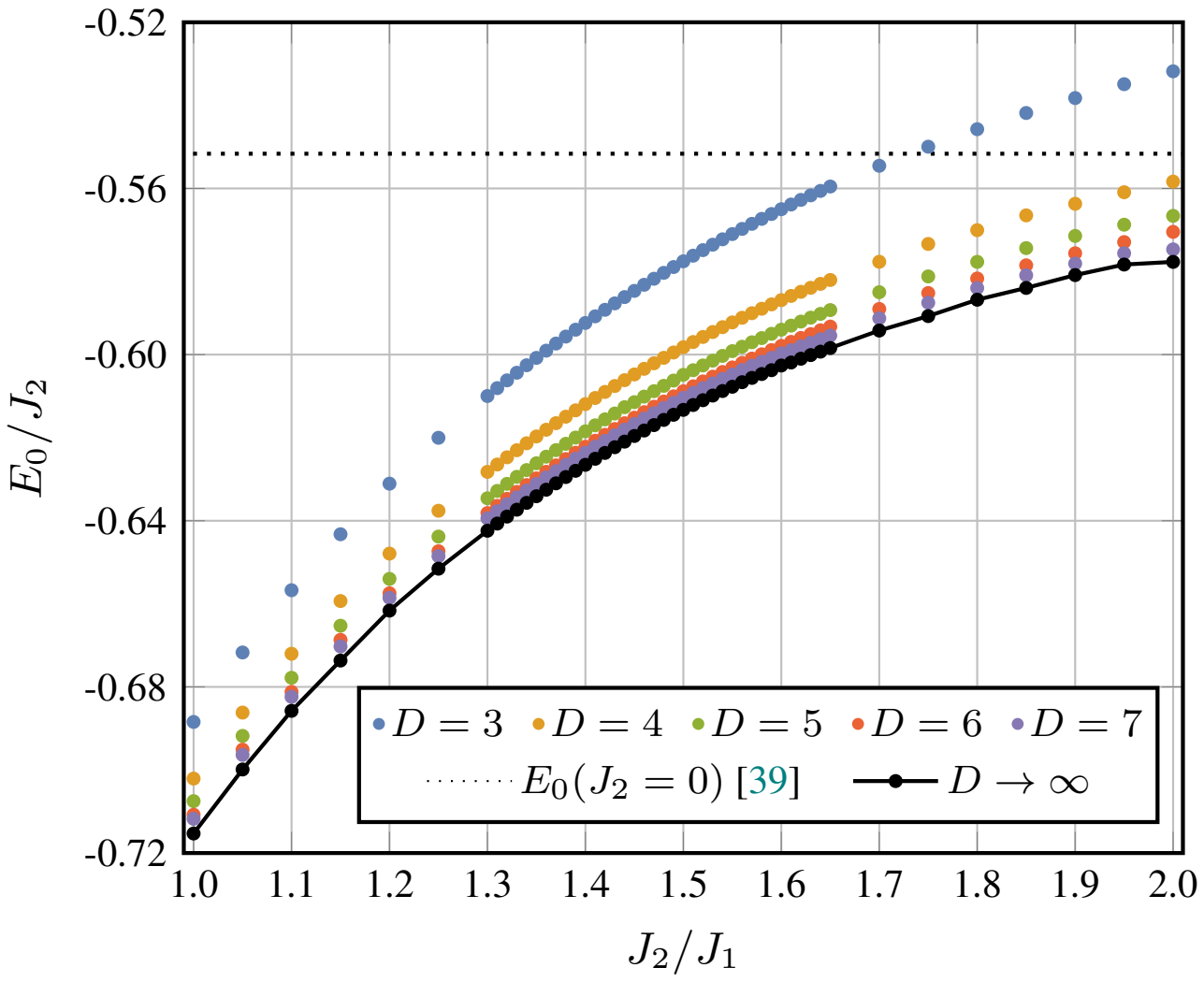
\begin{figure}[!hbp]
  \centering
  \begin{tikzpicture}

  \begin{axis}[
      xlabel=$J_2/J_1$,
      ylabel=$E_0/J_2$,
      width=\columnwidth,
      label style={font=\small},
      tick label style={font=\footnotesize},
      every axis/.append style={thick},
      /tikz/mark size=1pt,
      xmajorgrids=true,
      ymajorgrids=true,
      xmin=0.99, xmax=2.01,
      ymin=-0.72, ymax=-0.52,
      xtick={1.0, 1.1, 1.2, 1.3, 1.4, 1.5, 1.6, 1.7, 1.8, 1.9, 2.0},
      xticklabels={1.0, 1.1, 1.2, 1.3, 1.4, 1.5, 1.6, 1.7, 1.8, 1.9, 2.0},
      ytick={-0.72, -0.68, -0.64, -0.60, -0.56, -0.52},
      yticklabels={-0.72, -0.68, -0.64, -0.60, -0.56, -0.52},
    ]

    \addplot[mathmColor1, only marks, mark=*] table [x=J2, y=D3] {data/mainEnergy.txt}; \label{plot:energy:D3}

    \addplot[mathmColor2, only marks, mark=*] table [x=J2, y=D4] {data/mainEnergy.txt}; \label{plot:energy:D4}

    \addplot[mathmColor3, only marks, mark=*] table [x=J2, y=D5] {data/mainEnergy.txt}; \label{plot:energy:D5}

    \addplot[mathmColor4, only marks, mark=*] table [x=J2, y=D6] {data/mainEnergy.txt}; \label{plot:energy:D6}

    \addplot[mathmColor5, only marks, mark=*] table [x=J2, y=D7] {data/mainEnergy.txt}; \label{plot:energy:D7}

    \addplot[color=black, dotted, domain=0.9:10.1, samples=100] {-0.55164}; \label{plot:energy:J2zero}

    \addplot[color=black, thick, mark=*, y filter/.expression={y/x}] coordinates {
      (1.00,-0.7152971240)
      (1.05,-0.7348774856)
      (1.10,-0.7543415114)
      (1.15,-0.7747056004)
      (1.20,-0.7939607034)
      (1.25,-0.8144283747)
      (1.30,-0.8351236279)
      (1.31,-0.8392942117)
      (1.32,-0.8434755596)
      (1.33,-0.8476625688)
      (1.34,-0.8518345241)
      (1.35,-0.8560411979)
      (1.36,-0.8602450539)
      (1.37,-0.8644624633)
      (1.38,-0.8686810712)
      (1.39,-0.8728893765)
      (1.40,-0.8771509630)
      (1.41,-0.8813687234)
      (1.42,-0.8856141967)
      (1.43,-0.8898883182)
      (1.44,-0.8941732619)
      (1.45,-0.8984134570)
      (1.46,-0.9026895290)
      (1.47,-0.9069582271)
      (1.48,-0.9112759066)
      (1.49,-0.9155907885)
      (1.50,-0.9199592020)
      (1.51,-0.9243300537)
      (1.52,-0.9286947989)
      (1.53,-0.9330966643)
      (1.54,-0.9375085039)
      (1.55,-0.9420056208)
      (1.56,-0.9463671031)
      (1.57,-0.9508149586)
      (1.58,-0.9553950116)
      (1.59,-0.9599702561)
      (1.60,-0.9642110942)
      (1.61,-0.9690661688)
      (1.62,-0.9736143865)
      (1.63,-0.9781977867)
      (1.64,-0.9828356100)
      (1.65,-0.9873877205)
      (1.70,-1.0101670778)
      (1.75,-1.0337958170)
      (1.80,-1.0562364819)
      (1.85,-1.0803256644)
      (1.90,-1.1036350259)
      (1.95,-1.1277333716)
      (2.00,-1.1553926594)
    }; \label{plot:energy:Dinf}

    \node[
      draw=black,
      fill=white,
      font=\footnotesize,
      anchor=north,
      inner sep=3pt
    ] at (rel axis cs:0.575, 0.20) {
      \pgfplotsset{legend image post style={xscale=0.6}}%
      \begin{tabular}{@{}c@{}}
        \ref{plot:energy:D3}\,$D = 3$ \enspace
        \ref{plot:energy:D4}\,$D = 4$ \enspace
        \ref{plot:energy:D5}\,$D = 5$ \enspace
        \ref{plot:energy:D6}\,$D = 6$ \enspace
        \ref{plot:energy:D7}\,$D = 7$ \\[2pt]
        \ref{plot:energy:J2zero}\,$E_0(J_2 = 0)$~\cite{Naumann2026} \quad
        \ref{plot:energy:Dinf}\,$D\rightarrow\infty$
      \end{tabular}
    };

  \end{axis}

\end{tikzpicture}
  \caption{Ground-state energy per spin $E_0$, rescaled by $J_2$, for the $J_1$-$J_2$ Heisenberg model. Colored symbols show finite-$D$ variational results. The black line shows the extrapolated estimates. The dotted line marks the nearest-neighbor reference energy \mbox{$E_0/J_2\simeq-0.55164$}~\cite{Naumann2026}, approached in the decoupled limit.}
  \label{fig:groundStateEnergy}
\end{figure}

Our main analysis covers $1 \le J_2/J_1 \le 2$.
We set \mbox{$J_1=1$} throughout.
This interval spans the transition from stripe to incommensurate spiral order and extends well into the spiral regime.
We concentrate the extrapolation analysis on this interval because the larger-coupling simulations are more demanding and provide fewer usable bond dimensions.
Results for $2\leq J_2/J_1\leq4$ with $D=4,\ldots,7$ are presented in App.~\ref{app:largeJ2} as a further check of the continuation of this regime.
Our analysis focuses on three complementary observables: the rescaled ground-state energy per spin $E_0/J_2$, the optimized spiral wave vector $\mathbf{k}=(0,k)$, and the squared magnetic order parameter $m^2$.
For $J_2/J_1\rightarrow\infty$, $E_0/J_2$ should approach the ground-state energy per spin of the regular nearest-neighbor triangular antiferromagnet.
As shown in Fig.~\ref{fig:groundStateEnergy}, the energies evolve towards this reference value as $J_2$ increases, consistent with the expected decoupling.
At the same time, the spread of the energies with PEPS bond dimension $D$ indicates that the finite-$D$ error remains appreciable.
Even though the decoupled limit is well understood, representing correlations on the three $J_2$ sublattices remains challenging for PEPS.
This again emphasizes why a direct optimization in the native triangular-lattice formulation is extremely challenging in this part of the phase diagram.
We also note that the $D = 2$ and $D = 3$ simulations are not competitive in this regime.
They capture too little entanglement to reproduce the dominant large-$J_2$ physics and, in unconstrained optimizations, substantially break the residual $C_s$ symmetry discussed in App.~\ref{app:symmetricPEPS}.
Enforcing the symmetry therefore leads to higher variational energies.
We omit $D=2$ from both fits and use $D=3$ only in the energy fit for $1\leq\alpha\leq2$.
The separate finite-$D$ comparison in App.~\ref{app:largeJ2} uses $D=4,\ldots,7$, including at the shared endpoint $\alpha=2$.

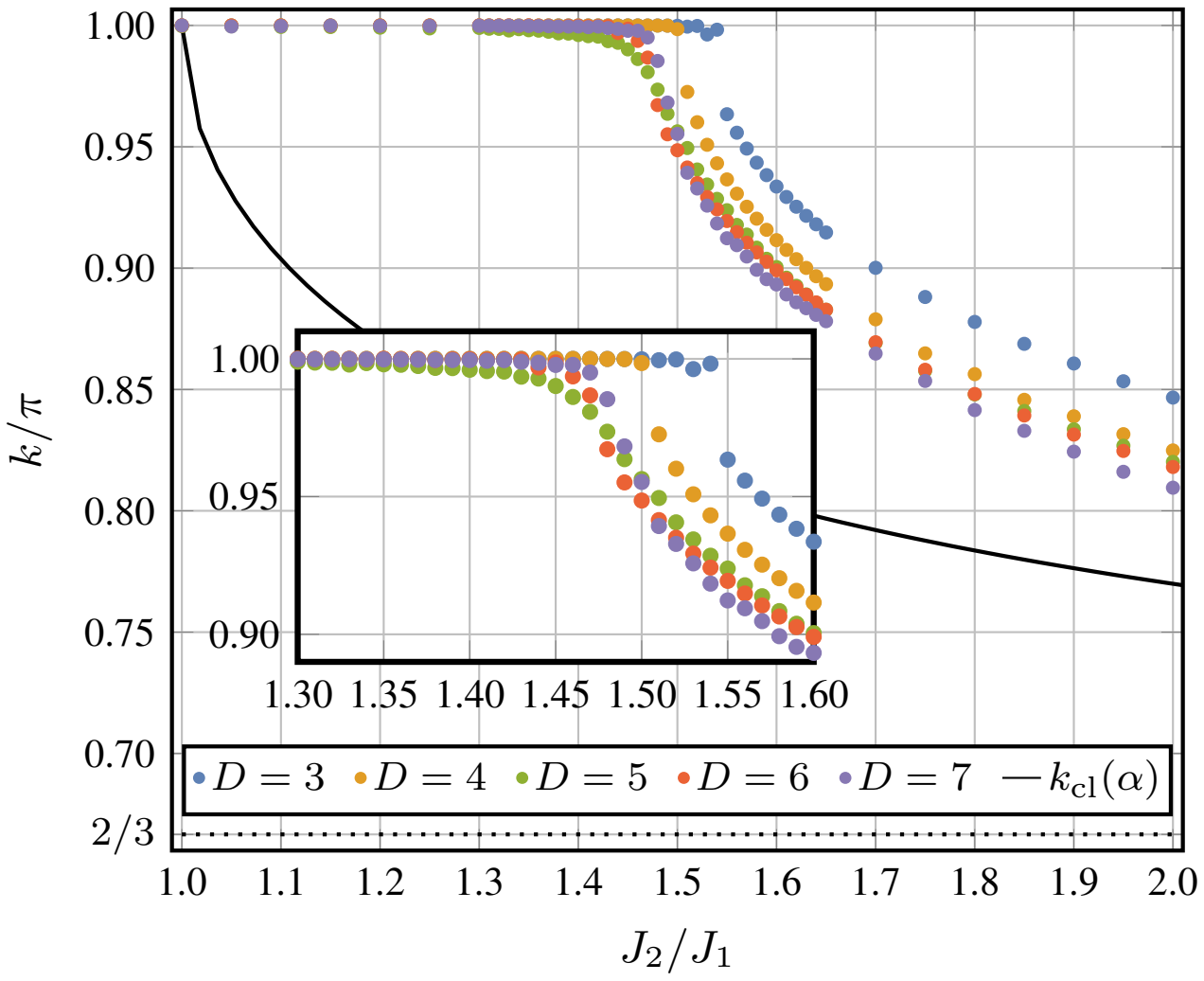
\begin{figure}[ht]
  \centering
  \begin{tikzpicture}

  \begin{axis}[
      xlabel=$J_2/J_1$,
      ylabel=$k/\pi$,
      width=\columnwidth,
      label style={font=\small},
      tick label style={font=\footnotesize},
      every axis/.append style={thick},
      /tikz/mark size=1pt,
      xmajorgrids=true,
      ymajorgrids=true,
      xmin=0.99, xmax=2.01,
      ymin=0.66, ymax=1.0066,
      xtick={1.0, 1.1, 1.2, 1.3, 1.4, 1.5, 1.6, 1.7, 1.8, 1.9, 2.0},
      xticklabels={1.0, 1.1, 1.2, 1.3, 1.4, 1.5, 1.6, 1.7, 1.8, 1.9, 2.0},
      ytick={2/3, 0.7, 0.75, 0.80, .85, 0.90, 0.95, 1.00},
      yticklabels={$2/3$, 0.70, 0.75, 0.80, 0.85, 0.90, 0.95, 1.00},
    ]

    \addplot[mathmColor1, only marks, mark=*] table [x=J2, y=D3] {data/spiralVectors.txt}; \label{plot:D3}

    \addplot[mathmColor2, only marks, mark=*] table [x=J2, y=D4] {data/spiralVectors.txt}; \label{plot:D4}

    \addplot[mathmColor3, only marks, mark=*] table [x=J2, y=D5] {data/spiralVectors.txt}; \label{plot:D5}

    \addplot[mathmColor4, only marks, mark=*] table [x=J2, y=D6] {data/spiralVectors.txt}; \label{plot:D6}

    \addplot[mathmColor5, only marks, mark=*] table [x=J2, y=D7] {data/spiralVectors.txt}; \label{plot:D7}

    \addplot[color=black, domain=1.0:10.0, samples=500] {acos(-1/2-1/(2*x))/180};  \label{plot:k_class}

    \addplot[
      domain=1.00:10.00,
      samples=100,
      color=black,
      dotted,
    ]
    {2/3}; \label{plot:2/3}

    \node[
      draw=black,
      fill=white,
      font=\footnotesize,
      anchor=north,
      inner sep=2pt
    ] at (rel axis cs:0.50, 0.125) {
      \begin{tabular}{@{}c@{}}
        \ref{plot:D3}\,$D=3$\hspace{6pt}%
        \ref{plot:D4}\,$D=4$\hspace{6pt}%
        \ref{plot:D5}\,$D=5$\hspace{6pt}%
        \ref{plot:D6}\,$D=6$\hspace{6pt}%
        \ref{plot:D7}\,$D=7$\hspace{6pt}%
        \scalebox{0.45}[1.0]{\ref{plot:k_class}}\,$k_{\rm cl}(\alpha)$
      \end{tabular}
    };

  \end{axis}

  \begin{axis}[
      axis background/.style={fill=white},
      width=0.60\columnwidth,
      height=0.45\columnwidth,
      every axis plot/.append style={very thick},
      legend image post style={xscale=0.4},
      legend cell align={left},
      label style={font=\footnotesize},
      tick label style={font=\footnotesize},
      every axis/.append style={very thick},
      /tikz/mark size=1pt,
      xmajorgrids=true,
      ymajorgrids=true,
      xshift=25.0,
      yshift=37.5,
      xmin=1.30,
      xmax=1.60,
      scaled x ticks=false,
      xtick = {1.30, 1.35, 1.40, 1.45, 1.50, 1.55, 1.60},
      xticklabels = {1.30, 1.35, 1.40, 1.45, 1.50, 1.55, 1.60},
      ymin=0.89,
      ymax=1.01,
      scaled y ticks=false,
      ytick = {0.90, 0.95, 1.00},
      yticklabels = {0.90, 0.95, 1.00},
    ]

    \addplot[mathmColor1, only marks, mark=*] table [x=J2, y=D3] {data/spiralVectors.txt};

    \addplot[mathmColor2, only marks, mark=*] table [x=J2, y=D4] {data/spiralVectors.txt};

    \addplot[mathmColor3, only marks, mark=*] table [x=J2, y=D5] {data/spiralVectors.txt};

    \addplot[mathmColor4, only marks, mark=*] table [x=J2, y=D6] {data/spiralVectors.txt};

    \addplot[mathmColor5, only marks, mark=*] table [x=J2, y=D7] {data/spiralVectors.txt};

  \end{axis}

\end{tikzpicture}
  \caption{Variationally optimized spiral wave vector $\mathbf k = (0, k)$ for the ground state of the $J_1$-$J_2$ Heisenberg model. The black solid line shows the classical pitch $k_{\rm cl}(\alpha)$ of Eq.~\eqref{eq:classicalSpiralVector}. In the limit \mbox{$J_2/J_1 \rightarrow \infty$}, this branch approaches the commensurate value $\mathbf k = (0, 2\pi/3)$ (dotted line).}
  \label{fig:spiralVectors}
\end{figure}

The first main objective of our study is to locate the coupling $\alpha_c$ at which stripe order with $\mathbf k=(0,\pi)$ gives way to an incommensurate spiral.
For a classical coplanar spiral with $\mathbf k=(0,k)$, the energy per spin of the Hamiltonian in Eq.~\eqref{eq:HeisenbergHamiltonian} is
\[
  \frac{E_{\rm cl}(k)}{J_1 S^2}
    =1+2\cos k+\alpha(2\cos k+\cos 2k).
\]
Along this branch, minimization over $\cos k\in[-1,1]$ gives $k=\pi$ up to the classical transition at $\alpha=1$.
For $\alpha\geq1$, the minimizing pitch is
\begin{align}
  k_{\rm cl}(\alpha) = \arccos\left( -\frac{1}{2} - \frac{1}{2\alpha} \right).
  \label{eq:classicalSpiralVector}
\end{align}
This classical result~\cite{Chubukov1992} provides a useful reference for the optimized quantum spiral vector shown in Fig.~\ref{fig:spiralVectors}.
Overall, the optimized wave vector follows the expected evolution, but the transition shifts from its classical value $\alpha=1$ to an estimated $\alpha_c\simeq1.45$.
Even at the upper end of the main interval, $\alpha = 2$, the optimized wave vector remains clearly separated from the decoupled-limit value $\mathbf{k} = (0, 2\pi/3)$, although it follows the classical trend towards this asymptote.
This again highlights the importance of the spiral PEPS construction.
Without the site-dependent rotations, a three-site periodic pattern of local moments cannot reproduce the optimized incommensurate spiral.

\begin{figure}[ht]
  \centering
  \begin{tikzpicture}

  \begin{axis}[
      xlabel=$J_2/J_1$,
      ylabel=$m^2$,
      width=\columnwidth,
      label style={font=\small},
      tick label style={font=\footnotesize},
      every axis/.append style={thick},
      /tikz/mark size=1pt,
      xmajorgrids=true,
      ymajorgrids=true,
      xmin=0.99, xmax=2.01,
      ymin=0.00, ymax=0.18,
      xtick={1.0, 1.1, 1.2, 1.3, 1.4, 1.5, 1.6, 1.7, 1.8, 1.9, 2.0},
      xticklabels={1.0, 1.1, 1.2, 1.3, 1.4, 1.5, 1.6, 1.7, 1.8, 1.9, 2.0},
      ytick={0.00, 0.03, 0.06, 0.09, 0.12, 0.15, 0.18},
      yticklabels={0.00, 0.03, 0.06, 0.09, 0.12, 0.15, 0.18},
    ]

    \addplot[mathmColor1, only marks, mark=*] table [x=J2, y=D3] {data/mainMagnetization.txt}; \label{plot:moment:D3}

    \addplot[mathmColor2, only marks, mark=*] table [x=J2, y=D4] {data/mainMagnetization.txt}; \label{plot:moment:D4}

    \addplot[mathmColor3, only marks, mark=*] table [x=J2, y=D5] {data/mainMagnetization.txt}; \label{plot:moment:D5}

    \addplot[mathmColor4, only marks, mark=*] table [x=J2, y=D6] {data/mainMagnetization.txt}; \label{plot:moment:D6}

    \addplot[mathmColor5, only marks, mark=*] table [x=J2, y=D7] {data/mainMagnetization.txt}; \label{plot:moment:D7}

    \addplot[color=black, dotted, domain=1.00:10.0, samples=500] {0.157^2}; \label{plot:moment:J2zero}

    \addplot[color=black, thick, mark=*, y filter/.expression={y^2}] coordinates {
      (1.00,0.3198326087)
      (1.05,0.3177213084)
      (1.10,0.3163233921)
      (1.15,0.3137029985)
      (1.20,0.3152507939)
      (1.25,0.3132163498)
      (1.30,0.3112154088)
      (1.31,0.3109024674)
      (1.32,0.3104036418)
      (1.33,0.3100196250)
      (1.34,0.3096852968)
      (1.35,0.3093024514)
      (1.36,0.3088985671)
      (1.37,0.3085130026)
      (1.38,0.3081162446)
      (1.39,0.3078734052)
      (1.40,0.3074008378)
      (1.41,0.3067985036)
      (1.42,0.3065938740)
      (1.43,0.3062743819)
      (1.44,0.3060144200)
      (1.45,0.3054680248)
      (1.46,0.3052202248)
      (1.47,0.3049436093)
      (1.48,0.3049349794)
      (1.49,0.3056437805)
      (1.50,0.3065621791)
      (1.51,0.3070907939)
      (1.52,0.3071816830)
      (1.53,0.3074577042)
      (1.54,0.3079866894)
      (1.55,0.3097023327)
      (1.56,0.3082870895)
      (1.57,0.3086134220)
      (1.58,0.3117410182)
      (1.59,0.3119339208)
      (1.60,0.3095728020)
      (1.61,0.3125534984)
      (1.62,0.3122843981)
      (1.63,0.3132614271)
      (1.64,0.3127835746)
      (1.65,0.3136581508)
      (1.70,0.3148042845)
      (1.75,0.3130535168)
      (1.80,0.3151928114)
      (1.85,0.3153290637)
      (1.90,0.3170291904)
      (1.95,0.3191255745)
      (2.00,0.3186071188)
    }; \label{plot:moment:Dinf}

    \node[
      draw=black,
      fill=white,
      font=\footnotesize,
      anchor=south west,
      inner sep=3pt
    ] at (rel axis cs:0.10, 0.25) {
      \pgfplotsset{legend image post style={xscale=0.6}}%
      \begin{tabular}{@{}c@{}}
        \ref{plot:moment:D3}\,$D = 3$ \enspace
        \ref{plot:moment:D4}\,$D = 4$ \enspace
        \ref{plot:moment:D5}\,$D = 5$ \enspace
        \ref{plot:moment:D6}\,$D = 6$ \enspace
        \ref{plot:moment:D7}\,$D = 7$ \\[2pt]
        \ref{plot:moment:J2zero}\,$m^2(J_2 = 0)$~\cite{Naumann2026} \quad
        \ref{plot:moment:Dinf}\,$D\rightarrow\infty$
      \end{tabular}
    };

  \end{axis}

\end{tikzpicture}
  \caption{Squared magnetic order parameter $m^2$ for the ground states of the $J_1$-$J_2$ model for various bond dimensions. The black line shows the extrapolated values in the limit of infinite bond dimension. The dotted line is the square of the extrapolated nearest-neighbor moment, $m^2\simeq(0.157)^2$, from Ref.~\cite{Naumann2026}.}
  \label{fig:orderParameter}
\end{figure}
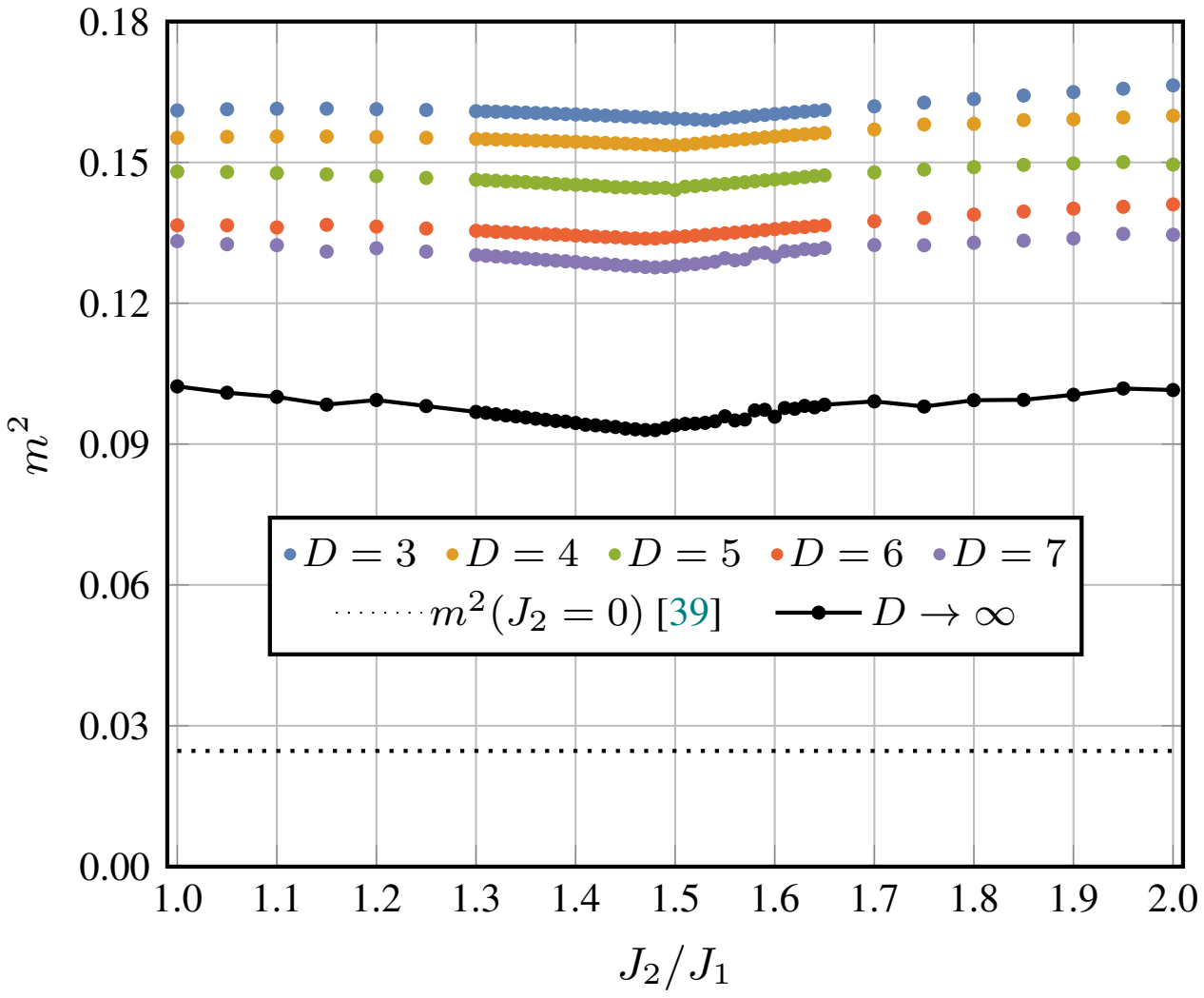

Finally, we present the squared magnetic order parameter $m^2$ in Fig.~\ref{fig:orderParameter}.
The extrapolated moment remains nonzero across the stripe-to-spiral transition, with a shallow minimum near the transition and no indication of an intervening nonmagnetic window.
At $\alpha=2$, the extrapolated value is $m_\infty\simeq0.319$, still well above the nearest-neighbor reference value.
Thus, the endpoint of the main interval resolves the spiral phase but should not be identified with the asymptotic decoupled regime.

\section{Conclusion}
\label{sec:conclusion}

In this work, we studied the spin-$1/2$ triangular-lattice $J_1$-$J_2$ Heisenberg antiferromagnet to test whether quantum fluctuations near the boundary with the collinear stripe phase can destroy incommensurate spiral order and give rise to a gapped $\mathbb{Z}_2$ spin liquid~\cite{Read1991,Sachdev1991,Capriotti2004b}.
The stripe-to-spiral transition of this model was pointed out as a possible location of a nonclassical ground state in the first spin-wave study~\cite{Jolicoeur1990}.
This was called into question soon afterwards~\cite{Chubukov1992}, and the \mbox{spin-$1/2$} problem was then left open.
We have addressed it with a coarse-grained spiral PEPS represented on an effective square lattice, in which the ordering wave vector is a variational parameter and the thermodynamic limit is taken from the outset.

Our results for $1\leq J_2/J_1\leq2$ provide, to our knowledge, the first quantitative account of how the spiral pitch and ordered moment evolve across this transition for $S=1/2$.
Stripe order extends to $\alpha_c\simeq1.45$, far beyond the classical stability limit $\alpha=1$.
The preference of quantum fluctuations for collinear states, which selects the stripes out of the degenerate classical manifold for $1/8<\alpha<1$~\cite{Jolicoeur1990,Chubukov1992,Korshunov1993,Lecheminant1995}, thus continues to operate where the classical stripe state is unstable.
It also keeps the wave vector of the spiral closer to $(0,\pi)$ than the classical result of Eq.~\eqref{eq:classicalSpiralVector}.
Within our resolution, the wave vector departs continuously from the stripe value and evolves towards $\mathbf{k}=(0,2\pi/3)$, and additional $D\geq4$ results through $J_2/J_1=4$ support the continuation of this trend towards the known ordered limit of three decoupled triangular antiferromagnets.
The extrapolated squared moment has a shallow minimum of $m_\infty^2\simeq0.09$ near the transition, compared with the classical value $1/4$.
This corresponds to $m_\infty\simeq0.30$, or about $60\%$ of the classical moment $S=1/2$.
We therefore find no evidence for a disordered spiral near this transition.

The persistence of order is consistent with the nature of the classical instability.
At the Lifshitz point of the square-lattice $J_1$-$J_3$ model, the stiffness vanishes in both directions~\cite{Capriotti2004b}, whereas the stripe state on the triangular lattice softens only along the direction in which its wave vector becomes incommensurate and remains stiff perpendicular to it~\cite{Chubukov1992}.
The infrared divergence of the square-lattice theory~\cite{Ioffe1988} is then absent.
Indeed, integrating $(c_\perp^2 q_\perp^2+\kappa q_\parallel^4)^{-1/2}$ over $q_\perp$ at fixed cutoff leaves only an integrable logarithmic singularity in $q_\parallel$.
The magnitude of the remaining fluctuations is a quantitative question.
For $S=1/2$, our extrapolations indicate a reduction of the ordered moment by about $40\%$ near the transition.

Whether a spin-rotation-invariant Heisenberg model on the triangular lattice realizes the disordered spiral thus remains an open question.
Extensions of the model that frustrate the stripe order further, for instance by longer-range exchange such as a third-neighbor coupling~\cite{Glittum2026}, are an interesting direction for future work.
A nonmagnetic phase adjacent to the spiral, if found, would be a natural candidate for the $\mathbb{Z}_2$ liquid.

On the methodological side, the square-lattice embedding does not provide a direct virtual bond along every triangular-lattice direction, but its lower tensor rank permits larger PEPS and environment bond dimensions, leading to more stable optimizations and finite-bond-dimension extrapolations in the main interval.
More broadly, this comparison shows that the geometrically faithful native triangular-lattice PEPS, despite its greater entanglement expressivity, is not yet necessarily the most effective ansatz at practically accessible bond and environment dimensions.
Further 
methodological advances in contraction and optimization are required to make it fully competitive in practice and establish it as a standard framework for triangular-lattice simulations.

\begin{acknowledgments}
  This work has been funded by the Deutsche Forschungsgemeinschaft (DFG, German Research Foundation) under the project number 277101999 -- CRC 183 (project B01), and the BMBF (MUNIQC-Atoms, FermiQP).
  We thank the ZEDV (IT support) of the physics department, Freie Universit\"{a}t Berlin, for computing time and technical support.
  In particular, we thank J.~Behrmann, C.~Hoffmann and J.~Dreger.
  J.~E.\ acknowledges funding from the ERC (DebuQC).
  Y.~I.\ acknowledges support from the Abdus Salam International Centre for Theoretical Physics through the Associates Programme, from the Simons Foundation through Grant No.~284558FY19, and from IIT Madras through the Institute of Eminence program for establishing QuCenDiEM (Project No.~SP22231244CPETWOQCDHOC). We also acknowledge support from the International Centre for Theoretical Sciences (ICTS) for participation in the program -- Second ICTS-ICTP Advanced School and Conference on Quantum Matter -- Correlated gapless phases (code: ICTS/QMCGP2026/12).
\end{acknowledgments}

\section*{AI Use Disclosure}
The authors used generative AI tools from OpenAI (GPT Astra) and Anthropic (Claude Opus and Claude Fable) to assist with code testing, data analysis, and manuscript editing. The authors reviewed and revised the manuscript in several stages and take full responsibility for the work.

\bibliography{references}

\appendix

\section{Residual reflection symmetry}
\label{app:symmetricPEPS}

\begin{figure}[hbt]
    \centering
    \includegraphics[scale = 1.0]{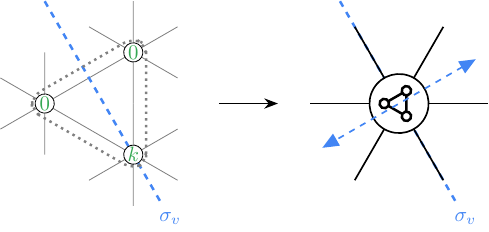}
    \caption{Structure of the elementary unit cell with ordering wave vector $\mathbf{k} = (0, k)$.
    The relative spiral wave vector rotations are displayed in green for the spin degrees of freedom within the coarse-grained unit cell: two of them have a trivial phase (due to $k_x=0$), while the third one has an effective relative phase of $\mathbf{k} \cdot \mathbf{r} = k$. This phase pattern is compatible with a $C_s$-symmetry for the variational ground state, with the reflection axis $\sigma_v$ being the only non-trivial symmetry element. This point-group symmetry can be exploited numerically by enforcing it in the tensor coefficients for both a triangular-lattice and a square-lattice PEPS. The action of the reflection axis $\sigma_v$ on the PEPS tensor permutes its virtual indices and physical spin indices simultaneously, leaving the third spin within the coarse-grained geometry fixed.}
    \label{fig:pointGroupSymmetry_largeJ2_1}
\end{figure}
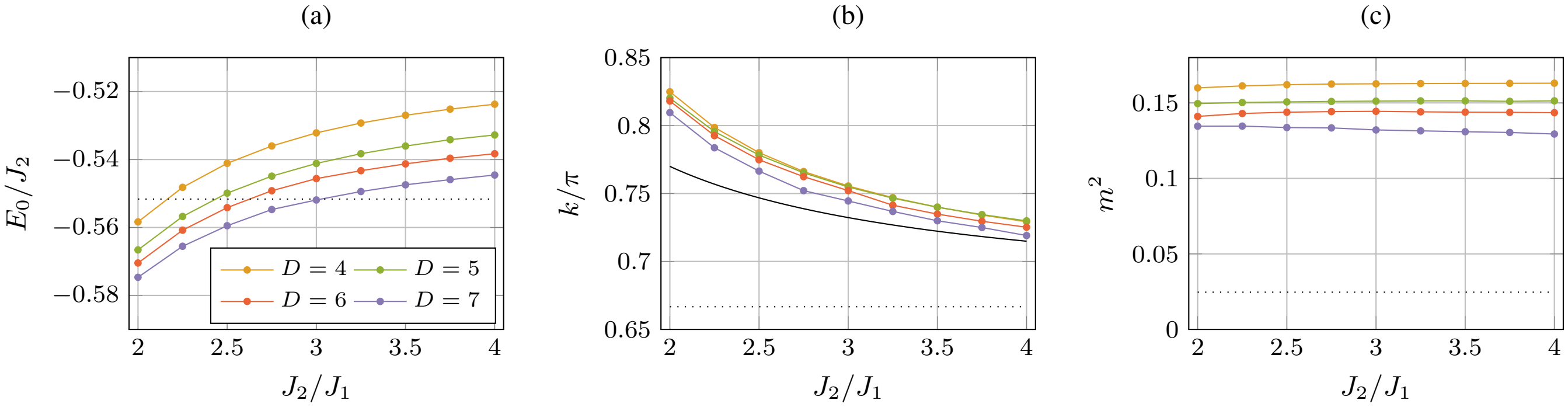
\begin{figure*}[t!]
    \centering
    \begin{tikzpicture}
\begin{axis}[width=0.325\textwidth,height=0.26\textwidth,xlabel=$J_2/J_1$,ylabel=$E_0/J_2$,xmin=1.95,xmax=4.05,ymin=-0.59,ymax=-0.51,xtick={2,2.5,3,3.5,4},label style={font=\small},tick label style={font=\footnotesize},title={(a)},title style={font=\small},xmajorgrids=true,ymajorgrids=true,legend style={font=\scriptsize,at={(0.98,0.02)},anchor=south east},legend columns=2]
\addplot[mathmColor2,mark=*,mark size=1pt,restrict x to domain=2:4] table[x=J2,y=D4] {data/mainEnergy.txt};
\addlegendentry{$D=4$}
\addplot[mathmColor3,mark=*,mark size=1pt,restrict x to domain=2:4] table[x=J2,y=D5] {data/mainEnergy.txt};
\addlegendentry{$D=5$}
\addplot[mathmColor4,mark=*,mark size=1pt,restrict x to domain=2:4] table[x=J2,y=D6] {data/mainEnergy.txt};
\addlegendentry{$D=6$}
\addplot[mathmColor5,mark=*,mark size=1pt,restrict x to domain=2:4] table[x=J2,y=D7] {data/mainEnergy.txt};
\addlegendentry{$D=7$}
\addplot[black,dotted,domain=2:4] {-0.55164};
\end{axis}
\end{tikzpicture}
\hfill
\begin{tikzpicture}
\begin{axis}[width=0.325\textwidth,height=0.26\textwidth,xlabel=$J_2/J_1$,ylabel=$k/\pi$,xmin=1.95,xmax=4.05,ymin=0.65,ymax=0.85,xtick={2,2.5,3,3.5,4},label style={font=\small},tick label style={font=\footnotesize},title={(b)},title style={font=\small},xmajorgrids=true,ymajorgrids=true,legend style={font=\scriptsize,at={(0.98,0.98)},anchor=north east},legend columns=2]
\addplot[mathmColor2,mark=*,mark size=1pt,restrict x to domain=2:4] table[x=J2,y=D4] {data/spiralVectors.txt};
\addplot[mathmColor3,mark=*,mark size=1pt,restrict x to domain=2:4] table[x=J2,y=D5] {data/spiralVectors.txt};
\addplot[mathmColor4,mark=*,mark size=1pt,restrict x to domain=2:4] table[x=J2,y=D6] {data/spiralVectors.txt};
\addplot[mathmColor5,mark=*,mark size=1pt,restrict x to domain=2:4] table[x=J2,y=D7] {data/spiralVectors.txt};
\addplot[black,dotted,domain=2:4] {0.6666666666666666};
\addplot[black,domain=2:4,samples=100] {acos(-1/2-1/(2*x))/180};
\end{axis}
\end{tikzpicture}
\hfill
\begin{tikzpicture}
\begin{axis}[width=0.325\textwidth,height=0.26\textwidth,xlabel=$J_2/J_1$,ylabel=$m^2$,xmin=1.95,xmax=4.05,ymin=0,ymax=0.18,ytick={0,0.05,0.10,0.15},scaled y ticks=false,yticklabel style={/pgf/number format/fixed},xtick={2,2.5,3,3.5,4},label style={font=\small},tick label style={font=\footnotesize},title={(c)},title style={font=\small},xmajorgrids=true,ymajorgrids=true,legend style={font=\scriptsize,at={(0.98,0.98)},anchor=north east},legend columns=2]
\addplot[mathmColor2,mark=*,mark size=1pt,restrict x to domain=2:4] table[x=J2,y=D4] {data/mainMagnetization.txt};
\addplot[mathmColor3,mark=*,mark size=1pt,restrict x to domain=2:4] table[x=J2,y=D5] {data/mainMagnetization.txt};
\addplot[mathmColor4,mark=*,mark size=1pt,restrict x to domain=2:4] table[x=J2,y=D6] {data/mainMagnetization.txt};
\addplot[mathmColor5,mark=*,mark size=1pt,restrict x to domain=2:4] table[x=J2,y=D7] {data/mainMagnetization.txt};
\addplot[black,dotted,domain=2:4] {0.024649};
\end{axis}
\end{tikzpicture}
    \caption{Additional finite-$D$ results for $2\leq J_2/J_1\leq4$: (a) rescaled energy per spin, (b) spiral wave vector, and (c) squared magnetic order parameter. Only $D=4,\ldots,7$ are retained and no $D\rightarrow\infty$ extrapolation is shown. Lines joining the symbols are only guides to the eye. Dotted horizontal lines show the decoupled-limit references $E_0/J_2\simeq-0.55164$, $k/\pi=2/3$, and $m^2\simeq(0.157)^2$~\cite{Naumann2026}. The black solid curve in (b) is the classical result of Eq.~\eqref{eq:classicalSpiralVector}.
    }
    \label{fig:largeJ2Checks}
\end{figure*}

The coarse-grained spiral ansatz retains a residual point-group symmetry that can be exploited to reduce the number of independent variational tensor parameters.
For the ordering wave vectors considered here, $\mathbf{k}=(0,k)$ with $k \in (2\pi/3,\pi]$, the spiral phase depends on one coordinate of the original triangular lattice only.
Within the three-site unit cell, two physical spins therefore acquire the same phase under the local spiral unitary, while the phase of the third spin differs from theirs by $\mathbf{k} \cdot \mathbf{r} = k$. This phase pattern is left invariant under a single reflection axis $\sigma_v$, which generates the residual $C_s$ symmetry of the variational state.
In the effective square-lattice representation, the reflection acts simultaneously on the four virtual indices and on the three physical spin indices inside the coarse-grained site, as shown schematically in Fig.~\ref{fig:pointGroupSymmetry_largeJ2_1}.
We construct the tensor from the invariant subspace of this combined permutation, which retains the reflection-symmetric spiral states considered here.

\section{Additional results at larger coupling}
\label{app:largeJ2}

To examine the continuation beyond the main interval, we also consider $2\leq J_2/J_1\leq4$ at bond dimensions \mbox{$D=4,\ldots,7$}.
The $D=3$ results are excluded from this comparison due to their limited accuracy in this regime.
With fewer usable bond dimensions, extrapolations become less reliable.
We therefore present only the finite-$D$ results in Fig.~\ref{fig:largeJ2Checks} and use them as a qualitative consistency check.
The optimized wave vector decreases towards $2\pi/3$ for each retained bond dimension.
For example, at $D=7$, $k/\pi$ decreases from approximately $0.810$ at $\alpha=2$ to $0.719$ at $\alpha=4$, bringing it closer to the decoupled-limit value $2/3$.
The finite-$D$ values of $m^2$ remain nonzero throughout this interval, with no abrupt suppression of the moment.
These observations support continued spiral order, although a nonzero finite-$D$ moment alone does not establish magnetic order in the $D\rightarrow\infty$ limit.
The energy and magnetization retain a noticeable bond-dimension dependence, and the moment remains well above the decoupled-limit reference.
Thus, these data extend the evidence for the spiral regime without establishing quantitative convergence to the decoupled limit.

\begin{figure}[t!]
  \centering
  \input{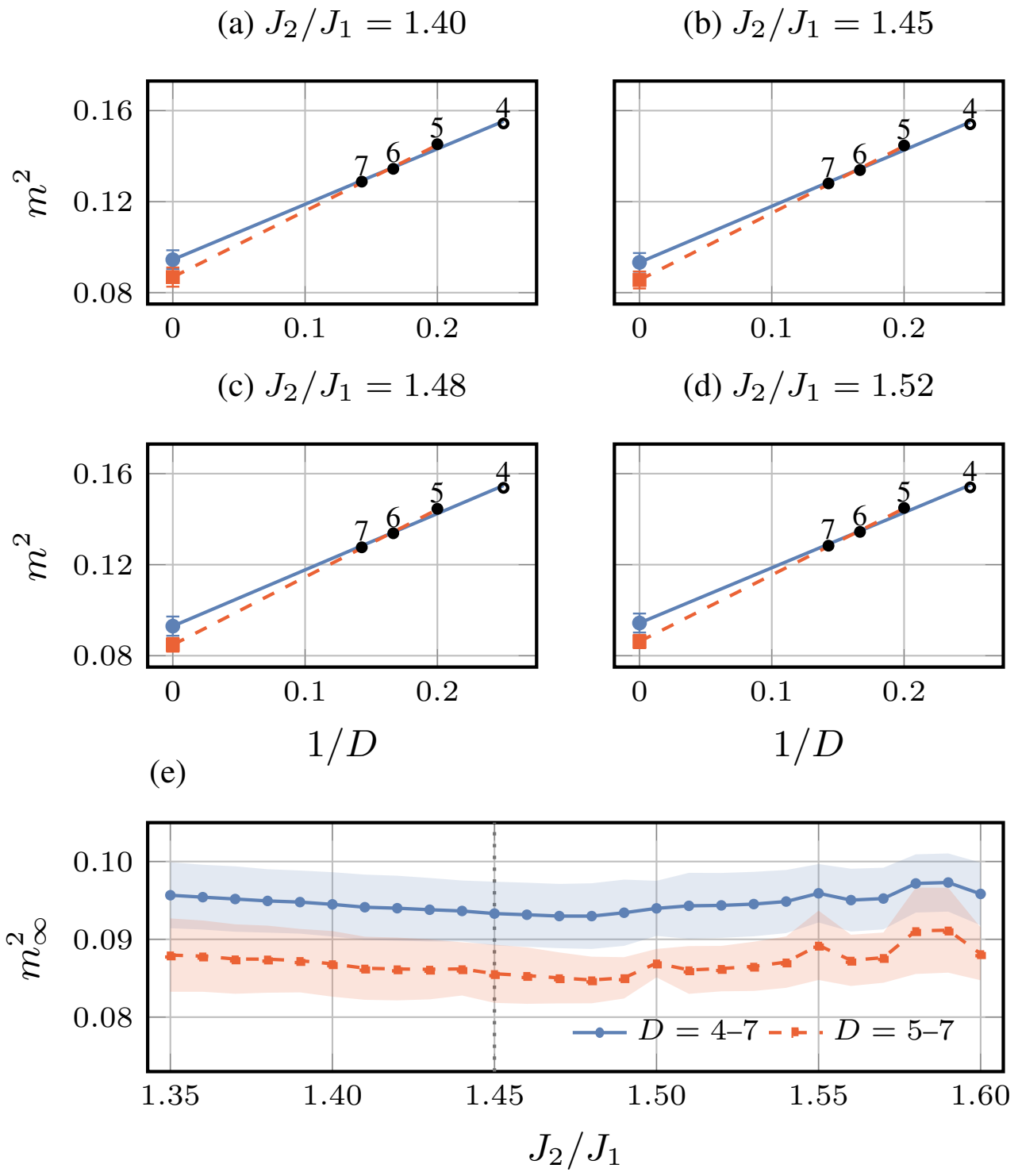}
  \caption{Sensitivity of the squared ordered moment to the fit window near the stripe-to-spiral transition. (a)--(d) Linear fits of $m^2$ versus $1/D$ at four representative couplings. Point labels indicate $D$. The open circle at $D=4$ enters only the $D=4$--$7$ fit. Colored symbols at $1/D=0$ show
  the intercepts $m_\infty^2$. (e) Comparison of the two intercepts as a function of $J_2/J_1$. The dotted line marks the estimated transition at $J_2/J_1\simeq1.45$. Error bars and shaded bands show one standard error of each fitted intercept, estimated from the residuals.}
  \label{fig:momentFitWindows}
\end{figure}

\section{Stability of the order parameter extrapolations}
\label{app:stabilityOrderParameterExtrapolations}

To assess the stability of the extrapolated magnetic order parameter, we fit $m^2$ linearly in $1/D$ using both \mbox{$D \in \{4,5,6,7\}$} and $D \in \{5,6,7\}$.
In Fig.~\ref{fig:momentFitWindows} we show the different extrapolations for several $J_2$ values near the transition from the stripe-ordered phase to the incommensurate phase, together with a comparison of the intercepts over a wider range of $J_2/J_1$.
Omitting $D=4$ systematically lowers the fitted intercept, but both fit windows give a finite nonzero ordered moment throughout the displayed interval.
The error bars describe the scatter about each fit and do not include systematic uncertainties from the extrapolation form, finite-$\chi$ contraction or incomplete optimization.

\begin{table}[b!]
  \centering
  \begingroup
  \small
  \setlength{\tabcolsep}{2.5pt}
  \medmuskip=1mu
  \begin{tabular}{@{}rrccccc@{}}
    \toprule
    $D$ & $\chi_{\rm opt}$ & $\chi$ tested & $g_{\rm last}$
      & $\Delta_{20}e$ & $\Delta_\chi e$ & $\Delta_\chi m^2$ \\
    \midrule
    3 &  36 & 36           & $8.5\mathbin{\times}10^{-5}$ & $9.4\mathbin{\times}10^{-8}$ & ---           & ---           \\
    4 &  64 & 64           & $8.3\mathbin{\times}10^{-5}$ & $5.9\mathbin{\times}10^{-8}$ & ---           & ---           \\
    5 & 100 & $100$--$135$ & $1.3\mathbin{\times}10^{-2}$ & $1.1\mathbin{\times}10^{-6}$ & $1.3\mathbin{\times}10^{-7}$ & $1.2\mathbin{\times}10^{-8}$ \\
    6 & 108 & $108$--$144$ & $8.8\mathbin{\times}10^{-3}$ & $6.6\mathbin{\times}10^{-6}$ & $2.8\mathbin{\times}10^{-7}$ & $3.0\mathbin{\times}10^{-8}$ \\
    7 & 112 & $112$--$154$ & $1.1\mathbin{\times}10^{-3}$ & $1.2\mathbin{\times}10^{-6}$ & $8.7\mathbin{\times}10^{-8}$ & $6.2\mathbin{\times}10^{-9}$ \\
    \bottomrule
  \end{tabular}
  \endgroup
  \caption{Representative numerical checks at $J_2/J_1=1.48$. Here $e=E_0/J_1$ is the energy per spin in units of $J_1$, $g_{\rm last}$ is the last logged gradient norm, and $\Delta_{20}e$ is the range of $e$ over the last twenty recorded optimization steps. The columns labeled $\Delta_\chi$ give the
  ranges over the tested environment dimensions at fixed tensor and pitch.}
  \label{tab:convergenceChecks}
\end{table}

\section{Optimization settings and checks}
\label{app:optimizationSettings}

At fixed PEPS bond dimension $D$, we optimize the tensor and spiral wave vector using a CTMRG environment of bond dimension $\chi_{\rm opt}$.
During optimization, we set both the CTMRG convergence tolerance and the tolerance of the linear solver used to compute the gradient to $10^{-7}$.
The nominal stopping criterion was a gradient norm below $10^{-4}$.
Table~\ref{tab:convergenceChecks} lists representative settings and diagnostics near the stripe-to-spiral transition.
In many of the $D = 6$ and $D = 7$ runs, the last recorded gradient norm was between $10^{-3}$ and $5\times10^{-3}$, with larger values in some runs.
The energy per spin $e$ could nevertheless vary by only $\mathcal{O}(10^{-6})$ over the last twenty recorded steps.
The gradient can be more sensitive than the energy to the finite-$\chi$ contraction, since its evaluation involves differentiating the CTMRG fixed point~\cite{Francuz2025,Burgelman2026}.

Near the stripe-to-spiral transition, where competing ordering wave vectors can be close in energy, the
optimized pitch can also be sensitive to small changes in the variational state.
We therefore report the late-iteration energy variation and the last recorded gradient norm separately.
To assess the sensitivity to the contraction at fixed $D$, we reevaluate the energy and squared ordered moment at several values of $\chi$, keeping the optimized tensor and spiral wave vector fixed.
Table~\ref{tab:convergenceChecks} shows the resulting variations for $D=5$ to $7$.
Since the wave vector component $k$ is itself a variational parameter, we assess its sensitivity by comparing states optimized separately at different $\chi_{\rm opt}$.
For example, at $D = 6$ and $J_2/J_1 = 1.48$, the runs at $\chi_{\rm opt} = 72$ and $\chi_{\rm opt} = 108$ differ by $2.6 \times 10^{-6}$ in $e$, $2.3 \times 10^{-5}$ in $m^2$, and $1.2 \times 10^{-4}$ in $k/\pi$.

These checks concern the individual finite-$D$ results.
The subsequent extrapolations in the main interval compare states optimized at different PEPS bond dimensions.
The intercept errors in Fig.~\ref{fig:momentFitWindows} are estimated from the scatter of the finite-$D$ data about each fit.
Residual contraction and optimization errors are separate sources of uncertainty.

\end{document}